\documentclass[journal]{IEEEtran}
\usepackage{amsthm}
\usepackage{graphics} 
\usepackage{epsfig} 
\usepackage{times} 
\usepackage{amsmath} 
\usepackage{amssymb}  
\usepackage{color}
\usepackage{algorithm}%
\usepackage{algorithmicx}%
\usepackage{algpseudocode}%
\usepackage{threeparttable}
\usepackage{multirow}
\usepackage{graphicx}

\usepackage{cite}
\usepackage[dvipsnames]{xcolor}
\usepackage{adjustbox}
\usepackage{array}
\usepackage{makecell}
\usepackage{url}
\usepackage{enumitem}
\usepackage[caption=false,font=footnotesize]{subfig}

\definecolor{paleorange}{rgb}{0.85, 0.45, 0.1} 
\definecolor{skyblue}{rgb}{0.1, 0.45, 0.8}     
\definecolor{palegreen}{rgb}{0.1, 0.6, 0.3}    

\newtheorem{theorem}{Theorem}
\newtheorem{proposition}{Proposition}
\newtheorem{corollary}{Corollary}
\usepackage{mdframed}

\newcommand{\rmsecell}[2]{%
  \begin{tabular}{@{}c@{}}
    #1\\
    (#2)
  \end{tabular}%
}

\newcommand{\singlecell}[1]{%
  \begin{tabular}{@{}c@{}}
    #1\\
    \phantom{(0.000)}
  \end{tabular}%
}

\newcommand{\boldrmsecell}[2]{%
  \begin{tabular}{@{}c@{}}
    $\mathbf{#1}$\\
    $\mathbf{(#2)}$
  \end{tabular}%
}

\newcommand{\notraining}{%
  \begin{tabular}{@{}c@{}}
    --\textsuperscript{\dag}
  \end{tabular}%
}

\newcommand{\noexperiment}{%
  \begin{tabular}{@{}c@{}}
    --\textsuperscript{*}
  \end{tabular}%
}
\begin{document}

\title{A Trustworthy Fuzzy State-Space Framework for Explainable Data-Driven System Identification
\thanks{This work was supported by MathWorks\textsuperscript{\textregistered} in part by a Research Grant awarded to T. Kumbasar. Any opinions, findings, conclusions, or recommendations expressed in this paper are those of the authors and do not necessarily reflect the views of MathWorks, Inc.}
\author{Ertuğrul Keçeci and Tufan Kumbasar}
\thanks{Ertuğrul Keçeci and Tufan Kumbasar are with AI and Intelligent Systems Laboratory, Istanbul Technical University, 34469, Istanbul, Türkiye  {\tt\small kececie@itu.edu.tr, kumbasart@itu.edu.tr}}%
\thanks{\textcolor{red}{This work has been submitted to the IEEE for possible publication. Copyright may be transferred without notice, after which this version may no longer be accessible.}}
}

\markboth{This work has been submitted to the IEEE for possible publication.}%
{Shell \MakeLowercase{\textit{et al.}}: Bare Demo of IEEEtran.cls for IEEE Journals}
\maketitle

\begin{abstract}
Data-driven System Identification (SysID) requires models that are not only accurate but also stable, interpretable, and reliably trainable. This work proposes \emph{explainable fuzzy state-space (xFSS)} models for trustworthy nonlinear SysID. xFSS employs an additive fuzzy state-space structure that preserves interpretability while providing stability-by-design consequent parameterization for stable state-transition dynamics. To capture coupled dynamics, xFSS employs a generalized fuzzy mapping that decouples the antecedent and consequent spaces, thereby increasing the model's representational capacity. The attention-based scheduler jointly governs the state-transition and output equation of the dynamic model, enabling flexible state--input scheduling and scheduling-dependent output dynamics while preserving rule-level interpretability. The proposed xFSS model admits a quasi-linear parameter-varying state-space representation, providing a control-oriented interpretation of the learned dynamics. An efficient end-to-end learning method is further developed to improve training reliability while preserving the fuzzy partitions. Experiments on SysID benchmarks demonstrate that xFSS achieves performance comparable to or better than state-of-the-art SysID models, while additionally providing stability guarantees, rule-level interpretability, and a control-oriented interpretation. These results establish xFSS as a promising approach to trustworthy data-driven SysID.
\end{abstract}

\IEEEpeerreviewmaketitle

\section{Introduction}
\IEEEPARstart{D}{ata}-driven system identification (SysID) provides a powerful means of modeling complex systems \cite{ review, dai2024deep}. Neural Ordinary Differential Equations (NODEs) and Neural State-Space (NSS) models have shown strong performance in SysID \cite{pillonetto2025deep,chen2018neural,cont_sysid,alvarez2020dynode}. Yet, their learned dynamics are generally difficult to interpret from a control-engineering perspective, while stability and training reliability are not inherently guaranteed.

\subsection{Motivation}

SysID is often expected to support not only accurate prediction but also subsequent analysis, monitoring, or control. We therefore consider \emph{trustworthy system identification} in terms of four complementary properties: \emph{accuracy, dynamic stability, interpretability, and training reliability}. Achieving these properties simultaneously is challenging, as increasing model capacity can improve predictive performance while making the learned dynamics more difficult to analyze.

\subsection{Related Work}

NSS models provide flexible SysID, but reliable and efficient multi-step learning remains challenging. Several State-Space (SS) frameworks address this issue by combining neural encoders with simulation-based training and truncated losses, reducing computational cost while improving training reliability \cite{beintema2023discrete,sertbacs2025stable,sime,sskan}. To improve numerical conditioning and training reliability, state-derivative normalization has been introduced  \cite{beintema2023continuous}. These studies highlight the importance of numerical conditioning and reliable multi-step training in SysID. 

Fuzzy Logic Systems (FLSs) provide an interpretable alternative for data-driven SysID \cite{shihabudheen2018recent,rafiei2022reliable, ovzbot2022evolving}. This interpretability can be incorporated into modeling through Fuzzy Ordinary Differential Equations (FODEs)\cite{guven2025fuzzy}. Explainable FODEs (xFODEs) enhance FODEs by decomposing the vector field into additive single-input FLSs with structured antecedent Membership Functions (MFs), thereby exposing the variable-wise contributions \cite{xfode}. Yet, as shown in this paper, xFODE constrains the states to an incremental realization, while its decomposition independently associates state- and input-related variables with individual FLSs, limiting its learning capacity.

Stability is an important consideration in data-driven SysID, both in terms of the stability of the learned dynamics and their numerical behavior during training \cite{review}. Poorly conditioned models can produce excessively large derivatives, leading to numerical errors during learning and, ultimately, NaN values \cite{kernel}. Stability analysis and stabilization of FLSs have been extensively studied \cite{5409609}; however, these approaches generally establish stability after model construction, primarily for analysis or controller design, rather than enforcing it during identification. In contrast, stability has been incorporated directly into the learning of NSS models \cite{beintema2023discrete,sertbacs2025stable,sime}, highlighting the role of stability-preserving parameterizations in reliable learning. 

Despite these advances, a framework for trustworthy SysID that jointly addresses accuracy, interpretability, stability, and training reliability in an interpretable form remains lacking.

\subsection{Main Contributions}
This work develops \emph{explainable fuzzy state-space (xFSS)} models for trustworthy data-driven SysID. The xFSS model enables stability-by-design and coupled dynamics while retaining an additive and interpretable structure. The resulting xFSS admits a quasi-LPV (qLPV) SS representation, providing a control-oriented interpretation. A reliable training method is also developed for xFSS. The main contributions are:

\begin{itemize}
\item \textbf{xFODE formulation and limitations:}
We interpret xFODE in a Linear Parameter Varying (LPV) form, exposing a control-theoretic interpretation of the learned nonlinear dynamics. We identify three key limitations: (i) the lack of stability, (ii) the inability to capture coupled dynamics, and (iii) a constrained state representation imposed by the incremental realization (See Section~\ref{sec:xfode}).

\item \textbf{Consequent-space design for stability:}
We address the stability issue by a stability-by-design parameterization of the consequents, embedding the stability constraint directly into the state-transition mapping (See Section~\ref{stabbydesign}).

\item \textbf{Antecedent-space design for coupled dynamics:}
We enhance the capacity of the FLS by decoupling the antecedent and consequent spaces to represent coupled dynamics. An attention-based scheduler is presented that generates antecedent-only scheduling variables, enabling context-aware fuzzy partitions (See Section~\ref{antdesign}).

\item \textbf{xFSS formulation:}
Building on these developments, we propose an xFSS for partially observable systems, in which states are estimated, and the dynamics and outputs are represented through generalized FLSs. xFSS admits a quasi-LPV (qLPV) SS model, providing a control-oriented interpretation of the dynamics (See Section~\ref{sec:xfss}).  

\item \textbf{Efficient end-to-end learning:}
We present an MF parameterization that enables the xFSS to be trained end-to-end efficiently. This parameterization facilitates reliable learning while preserving the structured fuzzy partition required for interpretation (See Section~\ref{sec:endtoend}).
\item \textbf{Comprehensive SysID evaluation:}
We evaluate the proposed xFSS models against neural and fuzzy models on SysID benchmarks. The evaluation considers SysID accuracy, stability, interpretability, and training reliability, demonstrating the benefits of the proposed SysID framework (See Section~\ref{sec:exp} and \textit{\textbf{Supplementary Material}}).
\end{itemize}
The results establish xFSS as a unified framework for trustworthy data-driven SysID, combining high identification performance with stability, interpretability, and reliable learning.

\section{Problem Formulation}
\subsection{SysID Formulation}

Consider the partially observable system with $\mathbf{x}(t_0)=\mathbf{x}_0$
\begin{equation}
\label{dynamics}
\begin{aligned}
\dot{\mathbf{x}}(t)
=
d\!\left(\mathbf{x}(t),\mathbf{u}(t)\right),
\quad \mathbf{y}(t)
=
h\!\left(\mathbf{x}(t)\right),
\end{aligned}
\end{equation}
where
$\mathbf{x}(t)\in\mathbb{R}^{n_x}$,
$\mathbf{u}(t)\in\mathbb{R}^{n_u}$,
and
$\mathbf{y}(t)\in\mathbb{R}^{n_y}$ are the state, input, and output vectors, respectively, while $d(\cdot)$ and $h(\cdot)$ represent the unknown state-transition and output mappings.

The SysID objective is to construct a model that accurately approximates the unknown dynamics and predicts the outputs.

\subsection{Neural and Fuzzy ODEs}
To represent the unknown dynamics $d(\cdot)$ in \eqref{dynamics}, NODEs \cite{chen2018neural} and FODEs \cite{guven2025fuzzy} employ a parameterized vector field $d^{\mathrm{\mathbf M}}(\cdot)$ ($\mathrm{\mathbf M} \in \{\mathrm{NN},\,\mathrm{FLS}\}$). Specifically, the unknown mapping $d(\mathbf{x}(t),\mathbf{u}(t))$ is
approximated by
\begin{equation} \label{neural_dynamics}
    \dot{\mathbf{x}}(t) = d^\mathrm{\mathbf M}\left(\mathbf{x}(t), \mathbf{u}(t); {\theta} \right)
\end{equation}
where ${\theta}$ is the parameter set. Given the initial condition $\mathbf{x}(t_0)$, the state trajectory over the interval $[t_0,\, t_1]$ is then:
\begin{equation}
\label{xtraj}
    \mathbf{x}(t_1) = \mathbf{x}(t_0) + \int_{t_0}^{t_1} d^\mathrm{\mathbf M}(\mathbf{x}(\tau),\, \mathbf{u}(\tau); \theta)\, d\tau.
\end{equation}
If the Euler integration method is used, then the discrete-time representation of \eqref{dynamics} is as follows: 
\begin{equation}
\label{discnonlin}
\begin{aligned}
    \mathbf{x}_{k+1} = \mathbf{x}_k + d^\mathrm{\mathbf M}(\mathbf{z}_k) \quad 
    \mathbf{y}_k = h(\mathbf{x}_k),
\end{aligned}
\end{equation}
where $\mathbf{z}_k = [\mathbf{x}_k;\ \mathbf{u}_k] \in \mathbb{R}^{n_z}$ is defined as $\mathbf{z}_k = [z_{1,k}, z_{2,k}, \dots, z_{n_z,k}]$ with $n_z = n_x + n_u$. 

\section{xFODE Formulation and Limitations} \label{sec:xfode}
Building upon the FODE, xFODE represents the state dynamics in an additive form as\cite{xfode}:
\begin{equation}
\label{xfode}
    \mathbf{x}_{k+1} = \mathbf{x}_k + \sum_{s=1}^{n_z} f_s(z_{s,k}; \boldsymbol{\theta}_s^f),
\end{equation}
where $f_s:\mathbb{R}\rightarrow\mathbb{R}^{n_x}$ denotes the single-input FLS associated with the variable $z_{s,k}$. Each mapping produces a vector-valued contribution to the derivative-like state update,  $ \hat{\mathbf{d}}_{s,k}:= f_s(z_{s,k}; \boldsymbol{\theta}_s^f), \quad \hat{\mathbf{d}}_{s,k} \in \mathbb{R}^{n_x}$. The additive decomposition enables each state and input variable to be interpreted through an individual FLS while modeling the dynamics. Here, $\mathbf{z}_k$ is defined with  $\mathbf{x}_k$, which is enforced during learning to follow the predefined \emph{incremental form}, as follows \cite{xfode}:
\begin{equation}
\label{incremental}
\mathbf{x}_k=
\left[
\mathbf{y}_k,\,
\Delta\mathbf{y}_k,\,
\ldots,\,
\Delta^{n_x-1}\mathbf{y}_k
\right]^{\top},
\end{equation}
with $\Delta^i \mathbf{y}_k = \Delta^{i-1}\mathbf{y}_k - \Delta^{i-1}\mathbf{y}_{k-1}, i = 1, \dots, n_x-1$. This representation establishes a direct correspondence between $\mathbf{x}_k$ and physically temporal quantities, such as velocity and acceleration, thereby enhancing the interpretability of the dynamics.

\subsection{Single-Input Fuzzy Vector Field} \label{sifls}
We define the FLS with an input $z$ and an $n_f$-dimensional output $\mathbf{d} = \begin{bmatrix}
d_1, \cdots, d_{n_f}
\end{bmatrix}^T
$. The rule base consists of $P$ rules,
\begin{equation}
R_{p}:\;
\text{If } z \text{ is } {A}_{p},
\text{ Then }
{\mathbf{\hat d}}
\text{ is }
\mathbf{d}_{p}(z),\text{ } (p=1,2,\ldots, P)
\end{equation}
where $\mathbf{d}_{p}(z)\in\mathbb{R}^{n_f \times 1}$ denotes the consequents,  
\begin{equation}
\label{consequent}
\mathbf{d}_{p}(z)
=
\mathbf{\mathbf m}_{p}z
+
\boldsymbol{\eta}_{p},
\end{equation}
with $\mathbf m_p, \boldsymbol{\eta}_p\in\mathbb{R}^{n_f}$ denoting the slope and bias, respectively. The antecedents are defined with triangular MFs $\mathcal{A}_{p}$ with:  
\begin{equation}
\label{trimf}
\mu_{p}(z)
=
\max
\left(
0,
\min
\left(
\frac{z-l_{p}}{c_{p}-l_{p}},
\frac{r_{p}- z}{r_{p}-c_{p}}
\right)
\right),
\end{equation}
where $l_{p}$, $c_{p}$, and $r_{p}$ denote the left endpoint, center, and right endpoint of the $p^{\mathrm{th}}$ MF, respectively. To obtain an interpretable fuzzy partition, neighboring MFs satisfy
\begin{equation}
\label{coup}
\begin{gathered}
\Delta_{p}^{l}=c_{p}-l_{p}, \quad \Delta_{p}^{r}=r_{p}-c_{p}, 
\\
c_{p+1}=c_{p}+\Delta_{p}^{r}, \quad \Delta_{p+1}^{l}= \Delta_{p}^{r}.
\end{gathered}
\end{equation}
These couplings enforce a Ruspini partition of the MFs, i.e., $\sum_{p=1}^{P}\mu_{p}(z)=1$. Thus, the fuzzy mapping becomes:
\begin{equation}
\label{flsinf}
    f(z;\boldsymbol{\theta}) =\sum_{p=1}^P\mu_{p}(z)\mathbf{d}_{p}(z),
\end{equation}
where $f:\mathbb{R}\rightarrow\mathbb{R}^{n_f}$. Substituting \eqref{consequent}
into \eqref{flsinf} yields
\begin{equation}
f(z;\boldsymbol{\theta}) =\sum_{p=1}^{P} \mu_p(z)\left(\mathbf m_p z+\boldsymbol{\eta}_p\right).
\end{equation}
which can be represented in the following compact affine form
\begin{equation}
\label{flsfinal}
f(z;\boldsymbol{\theta})
=
\mathbf m(z)\,z
+
\boldsymbol{\eta}(z).
\end{equation}
\begin{equation}
\label{scheduled}
\mathbf m(z)
=
\sum_{p=1}^{P}
\mu_p(z)\mathbf m_p,
\qquad
\boldsymbol{\eta}(z)
=
\sum_{p=1}^{P}
\mu_p(z)\boldsymbol{\eta}_p.
\end{equation}

\subsection{State-Space Interpretation and Limitations}
\label{sec:xfodess}
xFODE represents dynamics in an interpretable manner, yet it does not explicitly reveal the underlying dynamics. Theorem \ref{thm:ss} shows that it admits an equivalent LPV representation.

\begin{theorem}[Equivalent LPV Realization]
\label{thm:ss}
Consider the xFODE model in \eqref{xfode}, where each FLS admits the affine representation
\begin{equation} \label{fsmain}
f_s(z_s;\boldsymbol{\theta}_s^f)
=
\mathbf m_s^f(z_s)z_s
+
\boldsymbol{\eta}_s^f(z_s).
\end{equation}
Then, xFODE admits the equivalent nonlinear SS realization
\begin{equation}
\label{xfodess}
\mathbf{x}_{k+1}
=
\mathbf{\mathbf A}(\mathbf{x}_k)\mathbf{x}_k
+
\mathbf{\mathbf B}(\mathbf{u}_k)\mathbf{u}_k
+
 \boldsymbol{\Phi}(\mathbf{x}_k,\mathbf{u}_k),
\end{equation}
where
\begin{equation}
\label{ssrep}
\begin{gathered}
\mathbf A(\mathbf{x}_k)
=
\mathbf I+ \mathbf M(\mathbf{x}_k),
\quad \mathbf M(\mathbf{x}_k)
=
\left[
\mathbf m_i^f(x_{i,k})
\right]_{i=1}^{n_x}, \\ 
\mathbf B(\mathbf{u}_k)
=
\left[
\mathbf m_{n_x+o}^f(u_{o,k})
\right]_{o=1}^{n_u}, \\
\boldsymbol{\Phi}(\mathbf{x}_k,\mathbf{u}_k)
=
\sum_{s=1}^{n_z}
\boldsymbol{\eta}_s(z_{s,k}),
\end{gathered}
\end{equation}
where $[\cdot]$ denotes column concatenation. 
\end{theorem}
\begin{proof}
Substituting \eqref{fsmain} into the xFODE update \eqref{xfode} gives
\begin{equation} 
\mathbf{x}_{k+1}
=
\mathbf{x}_k
+
\sum_{s=1}^{n_z}
\mathbf m_s^f(z_{s,k})z_{s,k}
+
\sum_{s=1}^{n_z}
\boldsymbol{\eta}_s^f(z_{s,k}).
\end{equation}
Reformulating the summation term as 
\[
\sum_{s=1}^{n_z}
\mathbf m_s^f(z_{s,k})z_{s,k}
=
\sum_{i=1}^{n_x}
\mathbf m_i^f(x_{i,k})x_{i,k}
+
\sum_{o=1}^{n_u}
\mathbf m_{n_x+o}^f(u_{o,k})u_{o,k}.
\]
and using the definitions in \eqref{ssrep}, we can define
\begin{equation}
\begin{split} 
\mathbf M(\mathbf{x}_k)\mathbf{x}_k
=
\sum_{i=1}^{n_x}
\mathbf m_i^f(x_{i,k})x_{i,k},\\
\mathbf B(\mathbf{u}_k)\mathbf{u}_k
=
\sum_{o=1}^{n_u}
\mathbf m_{n_x+o}^f(u_{o,k})u_{o,k}.
\end{split}
\end{equation}
Thus, $\mathbf{x}_{k+1}
=
\bigl(\mathbf I+ \mathbf M(\mathbf{x}_k)\bigr)\mathbf{x}_k
+
\mathbf B(\mathbf{u}_k)\mathbf{u}_k
+
\boldsymbol{\Phi}(\mathbf{x}_k,\mathbf{u}_k),$
which is identical to \eqref{xfodess}.
\end{proof}

Theorem~\ref{thm:ss} establishes an LPV realization of xFODE, with
$\mathbf A(\mathbf{x}_k)$ governing state evolution,
$\mathbf B(\mathbf{u}_k)$ capturing the input influence, and
$\boldsymbol{\Phi}(\mathbf{x}_k,\mathbf{u}_k)$ representing the affine
offset. Unlike NODE/FODE, which learn the dynamics through a single
high-dimensional mapping, xFODE decomposes the state and
input contributions across individual FLSs: each $x_i$
defines the $i^{\mathrm{th}}$ column of $\mathbf A(\mathbf{x}_k)$,
while each $u_o$ generates the $o^{\mathrm{th}}$ column
of $\mathbf B(\mathbf{u}_k)$. Yet, this also introduces three main limitations:
\begin{enumerate}[label=\textbf{L-\arabic*}:]
    \item Theorem~\ref{thm:ss} exposes issues originating from the consequents: (1) the bias parameters $\boldsymbol{\eta}_{s,p}^f$ introduce $\boldsymbol{\Phi}(\mathbf{x}_k,\mathbf{u}_k)$, preventing a conventional LPV model representation and obscuring the interpretation of the dynamics, (2) $\mathbf A(\mathbf{x}_k)$ is learned with no stability guarantees. 

    \item The SS realizations also expose a limitation originating from the fuzzy antecedent space. Specifically, $\mathbf A(\mathbf{x}_k)$ and $\mathbf B(\mathbf{u}_k)$ are independently scheduled by  $\mathbf{x}_k$ and $\mathbf{u}_k$, respectively. Thus, it cannot capture coupled dynamics.
    \item xFODE represents the dynamics with the state vector $\mathbf{x}_k$ constrained during learning to match the incremental realization in \eqref{incremental} \cite{xfode}. Thus, the learned state representation is fixed \emph{a priori} by the selected output differences, limiting its ability to capture the underlying dynamics.
\end{enumerate}
    
\section{Consequent Space Design: Stability by Design} \label{stabbydesign}

To address limitation \textbf{L-1}, we redesign the consequent parameterization in two complementary steps. First, the consequent bias terms are removed, i.e.,
$\boldsymbol{\eta}_{s}^{f}(\tilde z_s)\equiv\mathbf0$,
which eliminates the affine term and yields the state update
\begin{equation}
\label{lpv}
\mathbf{x}_{k+1}
=
\mathbf A(\mathbf{x}_k)\mathbf{x}_k
+
\mathbf B(\mathbf{u}_k)\mathbf{u}_k,
\end{equation}
which admits an interpretable LPV-like representation whose local dynamics are described by $\mathbf A(\mathbf{x}_k)$ and $\mathbf B(\mathbf{u}_k)$. Then, to guarantee local stability by construction, we constrain the eigenvalues of $\mathbf A(\mathbf{x}_k)$
using the Gershgorin Circle Theorem.

\begin{theorem}[Gershgorin Circle Theorem \cite{gershgorin1931uber}]
\label{thm:gershgorin}
Let $\mathbf{A}$ have columns $\mathbf a_i$. For each column $i$, define ${rs}_i= \sum_{j\neq i}|a_{j,i}|$. Denote by $\mathbb{D}(a_{i,i},{rs}_i)$ the closed disc centered at $a_{i,i}$ with radius ${rs}_i$. By the Gershgorin Circle Theorem, every eigenvalue of $\mathbf{A}$ lies within at least one of these Gershgorin discs. 
\end{theorem}

By Theorem~\ref{thm:gershgorin}, it is sufficient to ensure that every Gershgorin disc of $\mathbf A(\mathbf{x}_k)$ remains inside the unit circle. Since the diagonal element and the off-diagonal column sum satisfy
\begin{equation}
\|\mathbf a_i(\mathbf{x}_k)\|_1
=
|a_{i,i}(\mathbf{x}_k)|
+
{rs}_i(\mathbf{x}_k),
\label{l1identity}
\end{equation}
local stability is guaranteed whenever $\|\mathbf a_i(\mathbf{x}_k)\|_1\le 1, \forall i$. Theorem \ref{thm:stability} shows that this condition can be satisfied through parameterizing the state-indexed consequents defining $\mathbf A(\mathbf{x}_k)$.

\begin{theorem}[Stability by Design]
\label{thm:stability}

Consider the LPV realization of xFODE
\begin{equation}
\mathbf{x}_{k+1}
=
\mathbf A(\mathbf{x}_k)\mathbf{x}_k
+
\mathbf B(\mathbf{u}_k)\mathbf{u}_k,
\end{equation}
where the state-indexed consequent vectors are parameterized by unconstrained variables
$\boldsymbol{\theta}_{i,p}^f\in\mathbb R^{n_x}$ according to
\begin{equation}
\overline{\mathbf m}_{i,p}^f
=
(1-\epsilon)
\frac{\boldsymbol{\theta}_{i,p}^f}
{\|\boldsymbol{\theta}_{i,p}^f\|_1},
\label{mbar}
\end{equation}
followed by
\begin{equation}
\mathbf m_{i,p}^f
=
\overline{\mathbf m}_{i,p}^f-\mathbf e_i,
\label{mshift}
\end{equation}
where $\epsilon>0$ is a prescribed stability margin and $\mathbf e_i$ denotes the $i^{\mathrm{th}}$ standard basis vector. Then, 
$\|\mathbf A(\mathbf{x}_k)\|_1
\le
1-\epsilon$,
and thus $\rho\!\left(\mathbf A(\mathbf{x}_k)\right) < 1$. Hence, every $\mathbf A(\mathbf{x}_k)$ is Schur stable.
\end{theorem}

\begin{proof}

Each column of the state-transition matrix satisfies
\begin{equation}
\label{acolumn}
\mathbf a_i(x_{i,k})
=
\mathbf e_i+\mathbf m_i^f(x_{i,k}),
\end{equation}
where
\begin{equation}
\mathbf m_i^f(x_{i,k})
=
\sum_{p=1}^{P}
\mu_{i,p}^f(x_{i,k})
\mathbf m_{i,p}^f.
\end{equation}
Substituting \eqref{mshift} gives
\begin{equation}
\label{mparam}
\begin{aligned}
\mathbf m_i^f(x_{i,k})=
\sum_{p=1}^{P}
\mu_{i,p}^f(x_{i,k})
\overline{\mathbf m}_{i,p}^f
-
\mathbf e_i,
\end{aligned}
\end{equation}
where the Ruspini partition property,
$\sum_{p=1}^{P}\mu_{i,p}^f(x_{i,k})=1$,
has been used. Then, by substituting \eqref{mparam} into \eqref{acolumn}, we obtain:
\begin{equation} 
\mathbf a_i(x_{i,k})
=
\sum_{p=1}^{P}
\mu_{i,p}^f(x_{i,k})
\overline{\mathbf m}_{i,p}^f.
\end{equation}
Applying the triangle inequality,
\begin{equation}
\begin{aligned}
\|\mathbf a_i(x_{i,k})\|_1
&\le
\sum_{p=1}^{P}
\mu_{i,p}^f(x_{i,k})
\left\|
\overline{\mathbf m}_{i,p}^f
\right\|_1 \\
&=
(1-\epsilon)
\sum_{p=1}^{P}
\mu_{i,p}^f(x_{i,k})
=
1-\epsilon,
\end{aligned}
\end{equation}
since
$\|\overline{\mathbf m}_{i,p}^f\|_1=1-\epsilon$. Hence, every column satisfies 
\begin{equation}
\|\mathbf A(\mathbf{x}_k)\|_1
=
\max_i
\|\mathbf a_i(x_{i,k})\|_1
\le
1-\epsilon.
\end{equation}
Finally, using the standard inequality $\rho(\mathbf A) \le \|\mathbf A\|_1$, it follows that $\rho\!\left(\mathbf A(\mathbf{x}_k)\right)\le 1-\epsilon< 1$, for every operating point. Thus, every local state-transition matrix is Schur stable. 
\end{proof}

\section{Antecedent Space Design: Coupled Dynamics} \label{antdesign}
To overcome \textbf{L-2}, we redesign the antecedent space while retaining the stability-by-design consequent structure. We first generalize the FLS by decoupling the antecedent and consequent spaces, thereby increasing its capacity. An attention-based scheduler then exploits this flexibility to extract coupled state--input information and construct the scheduling variables. Incorporating the resulting structure into \eqref{xfode} yields a qLPV realization capable of representing coupled dynamics.

\subsection{Generalized Single-Input Fuzzy Mapping} \label{sec:generalizedmapping}

To decouple the scheduling mechanism from the local affine dynamics, we generalize the FLS by introducing separate variables for the antecedents and consequents. We define:
\begin{equation}
R_{p}:\;
\text{If } \tilde{z} \text{ is } A_{p},
\text{ Then }
\hat{\mathbf d}
\text{ is }
\mathbf d_{p}(z),
\end{equation}
where the scheduling variable $\tilde z$ is employed exclusively to evaluate the antecedent MF according to \eqref{trimf}, while the consequents remain identical to those defined in \eqref{scheduled}. 

The resulting fuzzy mapping becomes
\begin{equation}
\label{flsdec}
\tilde f(\tilde z,z;\boldsymbol{\theta})
=
\frac{\sum_{p=1}^{P}
{\mu}_{p}(\tilde z)\,
\mathbf d_p(z)}
{\sum_{p=1}^{P}
{\mu}_{p}(\tilde z)}
=
\sum_{p=1}^{P}
{\mu}_{p}(\tilde z)\,
\mathbf d_p(z),
\end{equation}
where
$\tilde f:\mathbb{R}\times\mathbb{R}\rightarrow\mathbb{R}^{n_x}$. Now, by substituting the affine consequent model in \eqref{consequent} into
\eqref{flsdec} yields
\begin{equation}
\tilde f(\tilde z,z;\boldsymbol{\theta})
=
\sum_{p=1}^{P}
{\mu}_{p}(\tilde z)
\left(
\mathbf m_p z
+
\boldsymbol{\eta}_p
\right).
\end{equation}
which can be represented in the following compact affine form: 
\begin{equation}
\label{flsfinaltilde}
\tilde f(\tilde z,z;\boldsymbol{\theta})
=
\tilde{\mathbf m}(\tilde z)\,z
+
\tilde{\boldsymbol{\eta}}(\tilde z),
\end{equation}
\begin{equation}
\label{scheduledtilde}
\tilde{\mathbf m}(\tilde z)
=
\sum_{p=1}^{P}
{\mu}_{p}(\tilde z)\mathbf m_p,
\qquad
\tilde{\boldsymbol{\eta}}(\tilde z)
=
\sum_{p=1}^{P}
{\mu}_{p}(\tilde z)\boldsymbol{\eta}_p.
\end{equation}
Thus, the mapping decouples the scheduling mechanism from the local affine models while preserving their original structure. The original FLS is recovered as the special case $\tilde z=z$.

\subsection{Attention-Based Scheduling}
\label{scheduling}

In this work, an attention mechanism is adopted to generate a scheduling variable $\tilde{\mathbf z}$ directly from the state--input vector,
\begin{equation}
\label{pseudoinp}
\tilde{\mathbf z}_k
=
F(\mathbf z_k),
\qquad
\mathbf z_k=[\mathbf x_k;\mathbf u_k].
\end{equation}
The mapping $F(\cdot)$ is implemented as
\begin{equation}
\label{attention}
F(\mathbf z_k)
=
\sigma
\!\left(
\mathbf W
(\boldsymbol{\alpha}_k
\odot
\mathbf z_k)
\right),
\end{equation}
where $\sigma(\cdot)$ bounds $\tilde{\mathbf z}_k\in[-1,1]^{n_z}$. The attention weights are computed as $\boldsymbol{\alpha}_k = \operatorname{softmax} (\mathbf W_a\mathbf z_k+\mathbf b_a)$, where $\mathbf W,\mathbf W_a\in\mathbb R^{n_z\times n_z}$ and $\mathbf b_a \in \mathbb R^{n_z \times 1}$. 

The scheduling variable $\tilde{\mathbf z}_k$ is processed by the MFs of the generalized FLS. As $\tilde{\mathbf z}_k$ is a nonlinear transformation of the original state--input vector ${\mathbf z}_k$ , the attention mechanism effectively reshapes the fuzzy partitions in the original operating space while preserving the triangular MFs in the scheduling space. Thus, $F(\cdot)$ not only provides $\tilde{\mathbf z}_k$ for fuzzy interpolation but also enables an adaptive partitioning of the original space. 
\subsection{State-Space Interpretation}
By integrating the generalized FLS with the attention layer, the xFODE architecture yields
\begin{equation}
\label{stateupdateftilde}
\mathbf{x}_{k+1}
=
\mathbf{x}_k
+
\sum_{s=1}^{n_z}
\tilde{f}_s(\tilde{z}_{s,k},\,z_{s,k};\boldsymbol{\theta}_s^f),
\end{equation}

\begin{theorem}[Equivalent qLPV Realization]\label{thm:qLPV}
Consider the xFODE in which each FLS is defined  with $\tilde{\boldsymbol{\eta}}_s^f(\tilde z_s)\equiv\mathbf0$
\begin{equation}
\label{fswithoutbias}
\tilde{f}_s(\tilde z_s,z_s;\boldsymbol{\theta}_s^f)
=
\tilde{\mathbf m}_s^f(\tilde z_s)\,z_s,
\end{equation}
Then, the xFODE admits the equivalent state-space realization
\begin{equation}
\label{xfodesstildez}
\mathbf{x}_{k+1}
=
\tilde{\mathbf A}(\tilde{\mathbf z}_k)\mathbf{x}_k
+
\tilde{\mathbf B}(\tilde{\mathbf z}_k)\mathbf{u}_k,
\end{equation}
where
\begin{equation}
\begin{gathered}   
\tilde{\mathbf A}(\tilde{\mathbf z}_k)
=
\mathbf I+\tilde{\mathbf M}(\tilde{\mathbf z}_k), \quad
\tilde{\mathbf M}(\tilde{\mathbf z}_k)
=
\left[
\tilde{\mathbf m}_i^f(\tilde z_{i,k})
\right]_{i=1}^{n_x},
\\
\tilde{\mathbf B}(\tilde{\mathbf z}_k)
=
\left[
\tilde{\mathbf m}_{n_x+o}^f(\tilde z_{n_x+o,k})
\right]_{o=1}^{n_u}.
\end{gathered}
\end{equation}
Thus, it constitutes a qLPV model scheduled by $\tilde{\mathbf z}_k$.
\end{theorem}
\begin{proof}
The proof follows directly from that of Theorem~\ref{thm:ss} by deploying \eqref{flsfinaltilde} with setting $\tilde{\boldsymbol{\eta}}_s^f(\tilde{z}_s)\equiv\mathbf{0}$ into \eqref{stateupdateftilde}.
\end{proof}

Theorem~\ref{thm:qLPV} shows that the generalized FLS preserves local interpretability while decoupling the antecedent and consequent spaces. This enables $\tilde{\mathbf A}(\tilde{\mathbf z}_k)$ and $\tilde{\mathbf B}(\tilde{\mathbf z}_k)$ to be jointly scheduled by $\tilde{\mathbf z}_k$, providing a qLPV model with more flexibility/capacity to capture coupled state--input dynamics.

\section{Explainable Fuzzy State-Space Models} \label{sec:xfss}

After addressing \textbf{L-1} and \textbf{L-2}, we address \textbf{L-3} by introducing an encoder for initial-state estimation and a fuzzy output mapping. These components extend the framework to partially observable systems, resulting in the proposed xFSS. The resulting xFSS retains the stability-by-design and attention-based scheduling, while admitting a qLPV SS interpretation.

\subsection{Initial State Estimation}

xFSS treats the system state as a variable that cannot be directly observed. Therefore, the initial state $\mathbf{x}_{\mathrm{init}}$ at the starting time index $k$ is estimated using a nonlinear encoder.
\begin{equation}
\label{encoder}
\mathbf{x}_{\mathrm{init}}
=
g(\mathbf{Y}_{k},\mathbf{U}_{k}; \boldsymbol{\theta}^g),
\end{equation}
where $g(\cdot)$ is a NN defined with $\tanh$ activation functions and 
\begin{equation} \label{history}
\begin{split}
\mathbf{Y}_{k}
=
\begin{bmatrix}
\mathbf y_{k-\tau_y+1}^{\!\top} &
\mathbf y_{k-\tau_y+2}^{\!\top} &
\cdots &
\mathbf y_{k}^{\!\top}
\end{bmatrix}^{\!\top},
\\
\mathbf{U}_{k}
=
\begin{bmatrix} 
\mathbf u_{k-\tau_u+1}^{\!\top} &
\mathbf u_{k-\tau_u+2}^{\!\top} &
\cdots &
\mathbf u_{k}^{\!\top}
\end{bmatrix}^{\!\top},
\end{split}
\end{equation}
denote the history vectors containing the most recent $\tau_y$ output and $\tau_u$ input samples at the $k^\text{th}$ time instant, respectively. 

\subsection{Explainable Output Mapping}

The states of xFSS provide an internal representation of the system rather than the measured system outputs. Thus, a mapping is required to reconstruct the output from the learned state. Similar to the state-transition model, we define it as:
\begin{equation}
\label{nonloutput}
\mathbf y_k
=
\sum_{s=1}^{n_z}
\tilde f_s
(
\tilde z_{s,k},
z_{s,k};
\boldsymbol{\theta}_s^h
),
\end{equation}
where $\tilde f_s:\mathbb R\times\mathbb R\rightarrow \mathbb R^{n_y}$ is implemented as in Section~\ref{sec:generalizedmapping}. Theorem \ref{thm:output} shows that it admits an SS output equation.

\begin{theorem}[Equivalent Output Equation]
\label{thm:output}
Consider \eqref{nonloutput}, where each generalized FLS admits 
\begin{equation}
\label{fso}
\tilde f_s
(
\tilde z_s,
z_s;
\boldsymbol{\theta}_s^h
)
=
\tilde{\mathbf m}_s^h(\tilde z_s)\,z_s
+
\tilde{\boldsymbol\eta}_s^h(\tilde z_s).
\end{equation}
Then, the output equation is equivalently represented as
\begin{equation}
\label{outss}
\mathbf y_k
=
\tilde{\mathbf C}
(
\tilde{\mathbf z}_k
)
\mathbf x_k
+
\tilde{\mathbf D}
(
\tilde{\mathbf z}_k
)
\mathbf u_k
+
\tilde{\boldsymbol\Psi}
(
\tilde{\mathbf z}_k
),
\end{equation}
where
\begin{equation}
\begin{gathered}
 \tilde{\mathbf C}
(
\tilde{\mathbf z}_k
)
=
\left[
\tilde{\mathbf m}_i^h
(
\tilde z_{i,k}
)
\right]_{i=1}^{n_x}, \\
\tilde{\mathbf D}
(
\tilde{\mathbf z}_k
)
=
\left[
\tilde{\mathbf m}_{n_x+o}^h
(
\tilde z_{n_x+o,k}
)
\right]_{o=1}^{n_u}, \\
\tilde{\boldsymbol\Psi}
(
\tilde{\mathbf z}_k
)
=
\sum_{s=1}^{n_z}
\tilde{\boldsymbol\eta}_s^h
(
\tilde z_{s,k}
).
\end{gathered}    
\end{equation}
\end{theorem}

\begin{proof}
The proof follows directly from Theorem~\ref{thm:ss} by substituting the generalized fuzzy mapping \eqref{flsfinaltilde} into \eqref{nonloutput}.
\end{proof}
In \eqref{outss}, $\tilde{\mathbf C}(\tilde{\mathbf z}_k)$ and $\tilde{\mathbf D}(\tilde{\mathbf z}_k)$ define the scheduling-dependent state-to-output and input--output feedthrough mappings, respectively. $\tilde{\boldsymbol\Psi}(\tilde{\mathbf z}_k)$ provides a scheduling-dependent term that increases the model's capacity by capturing output characteristics and operating-point-dependent effects. Since it appears only in the output equation, the dynamics are unaffected. Thus, the mapping enhances input--output representation without compromising the stability guarantee imposed through $\tilde{\mathbf A}(\tilde{\mathbf z}_k)$. 

\subsection{State-Space Interpretation}

By combining the SS interpretation (Theorem~\ref{thm:ss}), the consequent-space design (Theorem~\ref{thm:stability}), the
antecedent-space design (Theorem~\ref{thm:qLPV}), and the output mapping (Theorem~\ref{thm:output}), the xFSS admits a qLPV SS representation as given in Corollary~\ref{cor:xFSS}.
\begin{corollary}[qLPV representation of xFSS]
\label{cor:xFSS}
The xFSS model can be represented as
\begin{equation}
\label{xFSS}
\begin{gathered}
\mathbf{x}_{k+1}
=
\tilde{\mathbf A}(\tilde{\mathbf z}_k)\mathbf x_k
+
\tilde{\mathbf B}(\tilde{\mathbf z}_k)\mathbf u_k, \quad \mathbf{x}_{\mathrm{init}}
=
g(\mathbf Y_k,\mathbf U_k).
\\
\mathbf y_k
=
\tilde{\mathbf C}(\tilde{\mathbf z}_k)\mathbf x_k
+
\tilde{\mathbf D}(\tilde{\mathbf z}_k)\mathbf u_k
+
\tilde{\boldsymbol\Psi}(\tilde{\mathbf z}_k),
\\
\tilde{\mathbf z}_k
=
F(\mathbf z_k),
\quad \mathbf z_k=[\mathbf x_k; \mathbf u_k]
\end{gathered}
\end{equation}
\end{corollary}
\noindent Thus, xFSS provides a trainable qLPV SS model that jointly learns states, stable state-transition dynamics, and interpretable fuzzy state and output mappings for SysID.

\section{End-to-End Learning of xFSS} \label{sec:endtoend}

This section first introduces an MF parameterization and then presents the end-to-end optimization problem of xFSS. 

\subsection{Stable and Efficient Antecedent MF Parameterization} \label{sec:Mfparam}

In the original xFODE\cite{xfode}, a generic antecedent MF, defined in \eqref{trimf}, was parameterized as $\mu_p(z) \text{ with } \boldsymbol{\theta}
= \left[\left\{\Delta_p^{l},\,\Delta_p^{r}\right\}_{p=1}^{P}, \,c_1\right]$. All parameters were optimized during training using parameterization tricks \cite{xfode}. Although this provides flexibility, the $\Delta_{p}^{l,r}$ may become arbitrarily small, resulting in steep MFs. Thus, the optimization becomes increasingly ill-conditioned since
$\lim_{\Delta_{p}^{l,r}\rightarrow0} \left|\partial\mu_{p}(z)/{\partial z}\right|=\infty$.
Moreover, steep MFs may deteriorate the continuity of $f(.)$.

To overcome these limitations, we propose an MF parameterization that preserves a fixed partition geometry through a global translation and dilation. The parameterization is determined by only two learnable scalar parameters, namely the scheduling gain $\kappa>0$ and the leftmost MF center $c_1$, i.e.,
\begin{equation}
\label{scaledmf}
\tilde{\mu}_{p}(z)
=
\mu_p(\kappa z),
\qquad
\boldsymbol{\tilde{\theta}}
=
[\kappa,\;c_1].
\end{equation}
The MF geometry is generated by setting identical MF widths,
\begin{equation}
\label{fixeddelta}
\Delta
=
\Delta_p^{l}
=
\Delta_p^{r}
=
\frac{2\kappa_{\mathrm{init}}}{P-1},
\qquad
\forall p,
\end{equation}
over the universe of discourse $[-\kappa_{\mathrm{init}},\,\kappa_{\mathrm{init}}]$, where $\kappa_{\mathrm{init}}>0$ denotes the initial value of the learnable scheduling gain $\kappa$. This construction yields a uniformly distributed Ruspini partition, whose geometry remains invariant throughout training. The leftmost center $c_1$ is the only learnable MF center and provides a global translation of the entire partition. The scheduling gain $\kappa$ globally scales the scheduling-variable domain. Thus, increasing $\kappa$ contracts the effective operating region of the antecedent partition, thereby increasing the scheduling sensitivity. The proposed parameterization directly controls the scheduling sensitivity, as formalized in Proposition~\ref{prop:sensitivity}.

\begin{proposition}[Bounded MF Sensitivity]
\label{prop:sensitivity}

Under the proposed MF parameterization
\eqref{scaledmf}--\eqref{fixeddelta}, the derivative of every normalized MF is constant over its linear segments and satisfies
\begin{equation}
\left|
\frac{\partial \tilde{\mu}_{p}(z)}
{\partial z}
\right|
=
\frac{\kappa(P-1)}
{2\kappa_{\mathrm{init}}}.
\end{equation}
Hence, the MF sensitivity remains finite for all admissible parameter values and is explicitly determined by the design parameters $\kappa$, $\kappa_{\mathrm{init}}$, and the number of MFs $P$. In particular, choosing $\kappa_{\mathrm{init}}\propto(P-1)$ preserves a constant upper bound on the MF sensitivity as the fuzzy partition is refined.

\end{proposition}

\begin{proof}
Each linear segment of the MF has slope magnitude $1/\Delta$. Applying the chain rule to  $\kappa z$ gives $\left|{\partial \tilde{\mu}_p(z)}/{\partial z} \right|= {\kappa}/{\Delta}$. Substituting
\(\Delta=2\kappa_{\mathrm{init}}/(P-1)\) yields the stated result.
\end{proof}
\noindent Moreover, we can deduce Corollary~\ref{cor:lipschitz} from Proposition~\ref{prop:sensitivity}. 
\begin{corollary}[Local Lipschitz Continuity]
\label{cor:lipschitz}
Under the proposed MF parameterization, the mapping $\tilde f(\tilde z,z)$ in \eqref{flsfinaltilde} is locally Lipschitz with respect to the scheduling variable $\tilde z \in[-1, 1]$.
\begin{equation}
\left\|
\frac{\partial \tilde f}
{\partial \tilde z}
\right\|
\le
\frac{\kappa}{\Delta}
\left(
\left\|
\mathbf m_{p}
-
\mathbf m_{p+1}
\right\|
|z|
+
\left\|
\boldsymbol\eta_{p}
-
\boldsymbol\eta_{p+1}
\right\|
\right),
\end{equation}
on every overlap region of two neighboring MFs. 
\end{corollary}

\begin{proof}
By Proposition~\ref{prop:sensitivity}, the derivative of every MF is uniformly bounded by
$\kappa/\Delta$.
Since only two neighboring MFs are active over each overlap region, differentiating the scheduled affine mapping
\eqref{flsfinaltilde} with respect to $\tilde z$ yields
$\frac{\partial \tilde f}{\partial \tilde z}=\frac{\partial \mathbf m}{\partial \tilde z}z+\frac{\partial\boldsymbol\eta}{\partial \tilde z}$,
where
$\frac{\partial \mathbf m}{\partial \tilde z} = \frac{\partial\tilde\mu_p}{\partial\tilde z}
(\mathbf m_p-\mathbf m_{p+1})$ and $\frac{\partial \boldsymbol\eta}{\partial \tilde z} = \frac{\partial\tilde\mu_p}{\partial\tilde z}
(\boldsymbol\eta_p-\boldsymbol\eta_{p+1}).$
Applying the triangle inequality together with Proposition~\ref{prop:sensitivity} gives the stated bound.
\end{proof}

To sum up, the proposed MF parameterization not only prevents gradient explosion but also ensures the smooth scheduling of local models.

\subsection{End-to-End Optimization}

The xFSS model is trained end-to-end using the framework in Algorithm~\ref{alg:alg1}\footnote{MATLAB implementation. [Online]. Available: A GitHub repo will be shared upon the acceptance of the paper}. Here, $\mathcal S$ is a collection of trajectories which is extracted from  $\mathcal D=\{\mathbf u_k,\mathbf y_k\}_{k=1}^{K}$, defined as:
$\mathcal S=\left\{
\left(\mathbf u_{0:N}^{\{j\}},
\mathbf y_{0:N}^{\{j\}}, \mathbf Y_{k}^{\{j\}}, \mathbf U_{k}^{\{j\}}
\right) \right\}_{j=1}^{\mathcal B}$,
where $N$ denotes the rollout horizon and $\mathcal B$ is the number of training trajectories.

The defined loss function is as follows:  
\begin{equation} \label{loss}
\min_{\boldsymbol{\theta}\in\mathcal C}
\mathcal L
=
\mathcal L_{\mathrm{pred}}
+
\lambda
\mathcal L_{\mathrm{enc}},
\end{equation} 
where $\lambda>0$ denotes the regularization coefficient. $\mathcal L_{\mathrm{pred}}$ term drives the identification of the dynamics by minimizing the multi-step output prediction error,
\begin{equation}
\mathcal L_{\mathrm{pred}}
=
\frac{1}{\mathcal B}
\sum_{j=1}^{\mathcal B}
\sum_{k=1}^{N}
\left\|
\mathbf y_k^{\{j\}}
-
\hat{\mathbf y}_k^{\{j\}}
\right\|_1,
\end{equation}
where $\hat{\mathbf y}_k^{\{j\}}$ denotes the output predicted by xFSS after propagating the state dynamics from the encoder-initialized state. Yet, $L_{\mathrm{pred}}$ term supervises xFSS only through the measured outputs. Since the state is not directly observable, an auxiliary encoder consistency loss, $\mathcal L_{\mathrm{enc}}$, inspired by~\cite{sime} is introduced to regularize the learned state-space representation,
\begin{equation}
\mathcal L_{\mathrm{enc}}
=
\frac{1}{\mathcal B}
\sum_{j=1}^{\mathcal B}
\sum_{k=1}^{N}
\left\|
\hat{\mathbf x}_k^{\{j\}}
-
\hat{\mathbf x}_{k}^{\{j\},\mathrm{enc}}
\right\|_1,
\end{equation}
where $\hat{\mathbf x}_k^{\{j\}}$ denotes the state propagated by xFSS, whereas
$\hat{\mathbf x}_{k}^{\{j\},\mathrm{enc}}$ is estimated by the encoder $
\hat{\mathbf x}_{k}^{\{j\},\mathrm{enc}} =g(\mathbf Y_k^{\{j\}}, \mathbf U_k^{\{j\}})$. Minimizing $\mathcal L_{\mathrm{enc}}$ encourages agreement between the propagated states and the encoder estimates, thereby regularizing the state trajectory and improving the consistency and stability of the learned SS representation \cite{sertbacs2025stable}.

\begin{algorithm}[t]
\caption{Training steps of xFSS}
\label{alg:alg1}
\begin{algorithmic}[1]
\State \textbf{Input:} Dataset $\mathcal D=\{\mathbf u_k,\mathbf y_k\}_{k=1}^{K}$,
state dimension $n_x$, rollout horizon $N$, encoder windows
$\tau_y,\tau_u$, mini-batch size $mbs$, epochs $E$, regularization coefficient $\lambda$
\State \textbf{Output:} Learned LP set $\boldsymbol\theta$
\State Initialize $\boldsymbol\theta$
\State Build trajectory set
$\mathcal S=\big\{
\mathbf u^{\{j\}}_{0:N},
\mathbf y^{\{j\}}_{0:N},
\mathbf Y^{\{j\}}_{0:N},
\mathbf U^{\{j\}}_{0:N}
\big\}_{j=1}^{\mathcal B}$

\For{$e=1$ to $E$}
    \For{\textbf{each} $mbs$ in $\mathcal{B}$}
        \State Select
        $\big\{
        \mathbf u^{\{j\}}_{0:N},
        \mathbf y^{\{j\}}_{0:N},
        \mathbf Y^{\{j\}}_{\tau_y},
        \mathbf U^{\{j\}}_{\tau_u}
        \big\}_{j=1}^{mbs}$

        \State $\hat{\mathbf x}^{\{j\}}_0 \gets g\!\left(\mathbf Y^{\{j\}}_0, \mathbf U^{\{j\}}_0 ;\boldsymbol{\theta}^g\right)$

        \For{$k=0$ to $N$}
            \State $\mathbf z_k^{\{j\}}
            \gets
            [\hat{\mathbf x}_k^{\{j\}};\mathbf u_k^{\{j\}}]$

            \State $\tilde{\mathbf z}_k^{\{j\}}
            \gets
            F(\mathbf z_k^{\{j\}}; \boldsymbol{\theta}^F)$
            \State $\hat{\mathbf x}_{k+1}^{\{j\}}
            \gets
            \hat{\mathbf x}_k^{\{j\}}
            + \sum_{s=1}^{n_z}        \tilde{f}_s(\tilde{z}_{s,k}^{\{j\}},\,z_{s,k}^{\{j\}};\boldsymbol{\theta}_s^f)$
            \State $\hat{\mathbf y}_k^{\{j\}}
            \gets
            \sum_{s=1}^{n_z} \tilde{f}_s(\tilde{z}_{s,k}^{\{j\}},\,z_{s,k}^{\{j\}};\boldsymbol{\theta}_s^h)$
        \EndFor

        \State $\hat{\mathbf x}^{\{j\},\mathrm{enc}}_{1:N} \gets g\!\left(\mathbf Y^{\{j\}}_{1:N}, \mathbf U^{\{j\}}_{1:N};\boldsymbol{\theta}^g \right)$

        \State Compute $\mathcal L$ via \eqref{loss}
        \State Compute $\partial\mathcal L/\partial\boldsymbol\theta$ via AD
        \State Update $\boldsymbol\theta$ using a DL optimizer
    \EndFor
\EndFor
\State \textbf{Return} $\boldsymbol\theta^*$
\end{algorithmic}   
\end{algorithm}

Unlike existing training frameworks for FLSs~\cite{beke2022more,xfode}, whose optimization typically involves multiple constrained parameters, the problem in \eqref{loss} requires only a single constraint on the parameter space, $\mathcal C = \left\{\boldsymbol{\theta} \;\middle|\;\kappa_s>0,\forall s \right\},$ while all remaining parameters in $\boldsymbol{\theta}$ are optimized without restrictions. This simplification stems from the proposed xFSS formulation: stability is guaranteed by Theorem \ref{thm:stability}, whereas the antecedent MF geometry is analytically enforced by the parameterization in \eqref{scaledmf}--\eqref{fixeddelta}. Thus, $\kappa_s>0,\forall s$ is enforced through the simple parameterization trick: $\kappa_s= |\kappa_s'|,$ where $\kappa_s'\in\mathbb{R}^s$ is the unconstrained optimization variable. Therefore, the resulting optimization problem is unconstrained, allowing standard DL optimizers, such as Adam, to be employed directly without additional projection or constraint-handling procedures.

\section{Experimental Results and Analysis} \label{sec:exp}
This section experimentally validates the proposed framework from three complementary perspectives. First, a progressive evaluation is conducted to quantify the contribution of each architectural enhancement. Then, xFSS is compared against state-of-the-art SysID models on benchmark datasets. We also show the control-theoretic interpretation of the xFSS.

Two families of explainable fuzzy models are evaluated:
\begin{itemize}
    \item \textbf{xFODE family:} xFODE and xFODE-S.
    \item \textbf{xFSS family:} xFSS, xFSS-S, xFSS-A, and xFSS-SA.
\end{itemize}
The xFODE and xFSS models serve as the baseline architectures, while the remaining variants progressively incorporate the proposed Stability-aware consequent-space (\textbf{-S}) and Attention-based antecedent-space (\textbf{-A}) design strategies. All models are trained with the MF parameterization given in Section \ref{sec:Mfparam}. The xFODE family is compared against the conventional NODE and FODE formulations. Likewise, the xFSS family is compared against the corresponding neural and fuzzy SS baselines, denoted by NSS and FSS, respectively. 

The SysID performance is evaluated by recursively propagating the model over the entire test dataset, with accuracy quantified using the RMSE. All experiments are repeated over 20 independent runs to ensure statistical reliability. Training robustness is assessed using the Failure Count (FC) metric, defined as the number of runs for which training does not converge or the test RMSE becomes NaN. Only successful runs are included when computing the reported RMSE statistics.

Complete implementation details, network architectures,  ablation studies, computational analyses, and extra interpretability analyses are provided in the \textit{\textbf{Supplementary Material}}.

\subsection{Progressive Evaluation of the Proposed Architectures}

This experiment quantifies the contribution of each architectural enhancement introduced throughout the proposed framework. Starting from the baseline explainable architectures (xFODE and xFSS), the proposed Stability-aware consequent-space design (\textbf{-S}) and Attention-based antecedent-space design (\textbf{-A}) are progressively incorporated to evaluate their impact on accuracy, robustness, and scalability. The experiments are conducted on the MR Damper (MRD)\cite{wang2009identification} and SI Engine (SIE) \cite{siengine} datasets using state dimensions $n_x\in\{5,15\}$. Tables~\ref{tab:si_engine_results} and~\ref{tab:mr_damper_results} lead to the following observations:
\begin{itemize}

\item \textbf{Explainable architectures:}
xFODE and the xFSS explicitly reveal the underlying SS structure, thereby improving interpretability. While the additional structural constraints in xFODE reduce the flexibility of the vector field and slightly degrade prediction accuracy compared with FODE, xFSS maintains performance comparable to FSS by exploiting the additional degrees of freedom introduced through its output equation.

\item \textbf{Stability-aware consequent-space design:}
The proposed consequent-space parameterization substantially improves robustness and scalability. NODE, FODE, and xFODE already encounter failures at $n_x=5$, and their performance deteriorates further for larger state dimensions ($n_x=15$), often resulting in complete training failure. In contrast, xFODE-S eliminates failed runs on both datasets. This improvement comes at the cost of a slight reduction in predictive performance compared to xFODE due to the constrained consequent space. A similar pattern is observed for the xFSS models, showing that the proposed stability-aware design supports reliable optimization at larger state dimensions and provides strong empirical evidence for Theorem~\ref{thm:stability}. 

\item \textbf{Attention-based antecedent-space design:}
The proposed attention-based scheduling consistently improves predictive accuracy by constructing an informative variable from the coupled state--input information. xFSS-A achieves the best performance on the MRD dataset, while matching the performance of FSS on the SIE dataset. The complete structure, xFSS-SA, enhances robustness and scalability, albeit at a slight cost to predictive accuracy.
\end{itemize}

To summarize, xFSS-SA offers the optimal trade-off between accuracy, interpretability, robustness, and scalability.

\begin{table}[t]
\centering
\caption{RMSE results for the SIE. Entries are reported as best RMSE (mean RMSE). Bold values denote the lowest mean RMSE}
\label{tab:si_engine_results}

\setlength{\tabcolsep}{3.5pt}
\renewcommand{\arraystretch}{1.05}

\begin{tabular}{|l|cc|cc|}
\hline
\multirow{2}{*}{\textbf{Model}}
& \multicolumn{2}{c|}{$\boldsymbol{n_x=5}$}
& \multicolumn{2}{c|}{$\boldsymbol{n_x=15}$} \\ \cline{2-5}

& \textbf{RMSE} & \textbf{\#FC}
& \textbf{RMSE} & \textbf{\#FC} \\ \hline

NODE
& $1.94 \ (2.26)$ & $8$
& -- & $20$ \\

FODE
& $2.66 \ (2.79)$ & $18$
& -- & $20 $\\

xFODE
& $6.05 \ (6.11)$ & $0$
& -- & $20$ \\

xFODE-S 
& $6.14 \ (6.26)$ & $0$
& $6.26 \ (6.40)$ & $0$ \\

NSS
& $2.26 \ (9.94)$ & $5$
& $3.40 \ (25.86)$ & $0$ \\

FSS
& $1.52 \ (1.94)$ & $0$
& $\mathbf{1.29 \ (1.61)}$ & $0$ \\

xFSS
& $2.04 \ (2.61)$ & $0$
& $1.75 \ (2.19)$ & $1$ \\

xFSS-S
& $1.97 \ (2.53)$ & $0$
& $1.78 \ (2.12)$ & $0$ \\

xFSS-A
& $1.44 \ (1.99)$ & $0$
& $1.42 \ (1.96)$ & $5$ \\

xFSS-SA
& $\mathbf{1.51 \ (1.89)}$ & $0$
& $1.27 \ (1.85)$ & $0$ \\ \hline

\end{tabular}
\end{table}

\begin{table}[t]
\centering
\caption{RMSE results for the MRD. Entries are reported as best RMSE (mean RMSE). Bold values denote the lowest mean RMSE}
\label{tab:mr_damper_results}

\setlength{\tabcolsep}{3.5pt}
\renewcommand{\arraystretch}{1.05}

\begin{tabular}{|l|cc|cc|}
\hline
\multirow{2}{*}{\textbf{Model}}
& \multicolumn{2}{c|}{$\boldsymbol{n_x=5}$}
& \multicolumn{2}{c|}{$\boldsymbol{n_x=15}$} \\ \cline{2-5}

& \textbf{RMSE} & \textbf{\#FC}
& \textbf{RMSE} & \textbf{\#FC} \\ \hline

NODE
& $6.56 \ (8.36)$ & $6$
& $9.90 \ (12.76)$ & $13$ \\

FODE
& $5.90 \ (8.88)$ & $3$
& $8.55$ & $19$ \\

xFODE
& $10.18 \ (10.90)$ & $9$
& -- & $20$ \\

xFODE-S
& $11.87 \ (12.38)$ & $0$
& $12.52 \ (12.88)$ & $0$ \\

NSS
& $4.09 \ (35.22)$ & $0$
& $4.89 \ (59.46)$ & $0$ \\

FSS
& $4.47 \ (5.24)$ & $0$
& $4.33 \ (5.17)$ & $0$ \\

xFSS
& $4.12 \ (5.28)$ & $2$
& $3.89 \ (4.97)$ & $1$ \\

xFSS-S
& $3.85 \ (5.16)$ & $0$
& $3.84 \ (5.19)$ & $0$ \\

xFSS-A 
& $\mathbf{3.05 \ (3.85)}$ & $0$
& $\mathbf{3.18 \ (3.80)}$ & $0$ \\

xFSS-SA
& $3.42 \ (4.22)$ & $0$
& $3.51 \ (4.14)$ & $0$ \\ \hline

\end{tabular}
\end{table}

\begin{table}[t]
\centering
\caption{RMSEs for the CED and CCT. Entries are reported as best RMSE (mean RMSE). Bold ones denote the lowest mean RMSE.}
\label{tab:benchmark_results_combined}
\setlength{\tabcolsep}{4pt}
\renewcommand{\arraystretch}{1.15}
\begin{tabular}{|l|cc|c|}
\hline
\multirow{2}{*}{\textbf{Model}}
& \multicolumn{2}{c|}{\textbf{CED}}
& \multirow{2}{*}{\textbf{CCT}} \\ \cline{2-3}

& \textbf{Set 1}
& \textbf{Set 2}
& \\ \hline

NSS ($n_x=8$)
& \rmsecell{$0.230$}{$0.255$}
& \rmsecell{$0.227$}{$0.251$}
& \notraining \\ \cline{1-4}

NSS ($n_x=15$)
& \rmsecell{$0.270$}{$0.311$}
& \rmsecell{$0.233$}{$0.338$}
& \notraining \\ \hline

FSS ($n_x=8$)
& \rmsecell{$0.100$}{$0.138$}
& \rmsecell{$0.066$}{$0.100$}
& \rmsecell{$0.252$}{$0.283$} \\ \cline{1-4}

FSS ($n_x=15$)
& \rmsecell{$0.086$}{$0.123$}
& \rmsecell{$0.063$}{$0.085$}
& \notraining \\ \hline

xFSS ($n_x=8$)
& \rmsecell{$0.090$}{$0.104$}
& \rmsecell{$0.054$}{$0.079$}
& \rmsecell{$0.287$}{$0.354$} \\ \cline{1-4}

xFSS ($n_x=15$)
& \rmsecell{$0.082$}{$0.097$}
& \boldrmsecell{0.050}{0.062}
& \rmsecell{$0.236$}{$0.294$} \\ \hline

xFSS-A ($n_x=8$)
& \rmsecell{$0.088$}{$0.102$}
& \rmsecell{$0.058$}{$0.075$}
& \boldrmsecell{0.245}{0.278} \\ \cline{1-4}

xFSS-A ($n_x=15$)
& \boldrmsecell{0.084}{0.096}
& \rmsecell{$0.049$}{$0.066$}
& \rmsecell{$0.246$}{$0.282$} \\ \hline

xFSS-SA ($n_x=8$)
& \rmsecell{$0.092$}{$0.120$}
& \rmsecell{$0.068$}{$0.103$}
& \rmsecell{$0.270$}{$0.308$} \\ \cline{1-4}

xFSS-SA ($n_x=15$)
& \rmsecell{$0.081$}{$0.098$}
& \rmsecell{$0.054$}{$0.085$}
& \rmsecell{$0.262$}{$0.304$} \\ \hline

DT Subnet \cite{beintema2023discrete}
& \rmsecell{$0.169$}{$0.187$}
& \rmsecell{$0.117$}{$0.155$}
& \rmsecell{$0.370$}{$0.970$} \\ \hline

CT Subnet \cite{beintema2023continuous}
& \rmsecell{$0.115$}{$0.143$}
& \rmsecell{$0.074$}{$0.100$}
& \rmsecell{$0.220$}{$0.300$} \\ \hline

Sparse Bayesian MLP \cite{zhou2022sparse}
& \rmsecell{$0.149$}{$0.187$}
& \rmsecell{$0.120$}{$0.134$}
& \rmsecell{$0.257$}{$0.428$} \\ \hline

Sparse Bayesian LSTM \cite{zhou2022sparse}
& \rmsecell{$0.121$}{$0.155$}
& \rmsecell{$0.097$}{$0.126$}
& \rmsecell{$0.362$}{$0.500$} \\ \hline

TSEM \cite{forgione2021continuous}
& \noexperiment
& \noexperiment
& \singlecell{$0.330$} \\ \hline

IO Stable CT ANN \cite{weigand2023input}
& \noexperiment
& \noexperiment
& \singlecell{$0.390$} \\ \hline

\end{tabular}
\begin{minipage}{\linewidth}
\footnotesize
\textsuperscript{\dag} No successful training run was obtained. (\#FC = 20) \\
\textsuperscript{*} No experiment was reported for the corresponding dataset.

\end{minipage}
\end{table}

\subsection{Comparison with State-of-the-Art Methods}

\begin{figure}[t]
    \centering
    \includegraphics[width=1\linewidth]{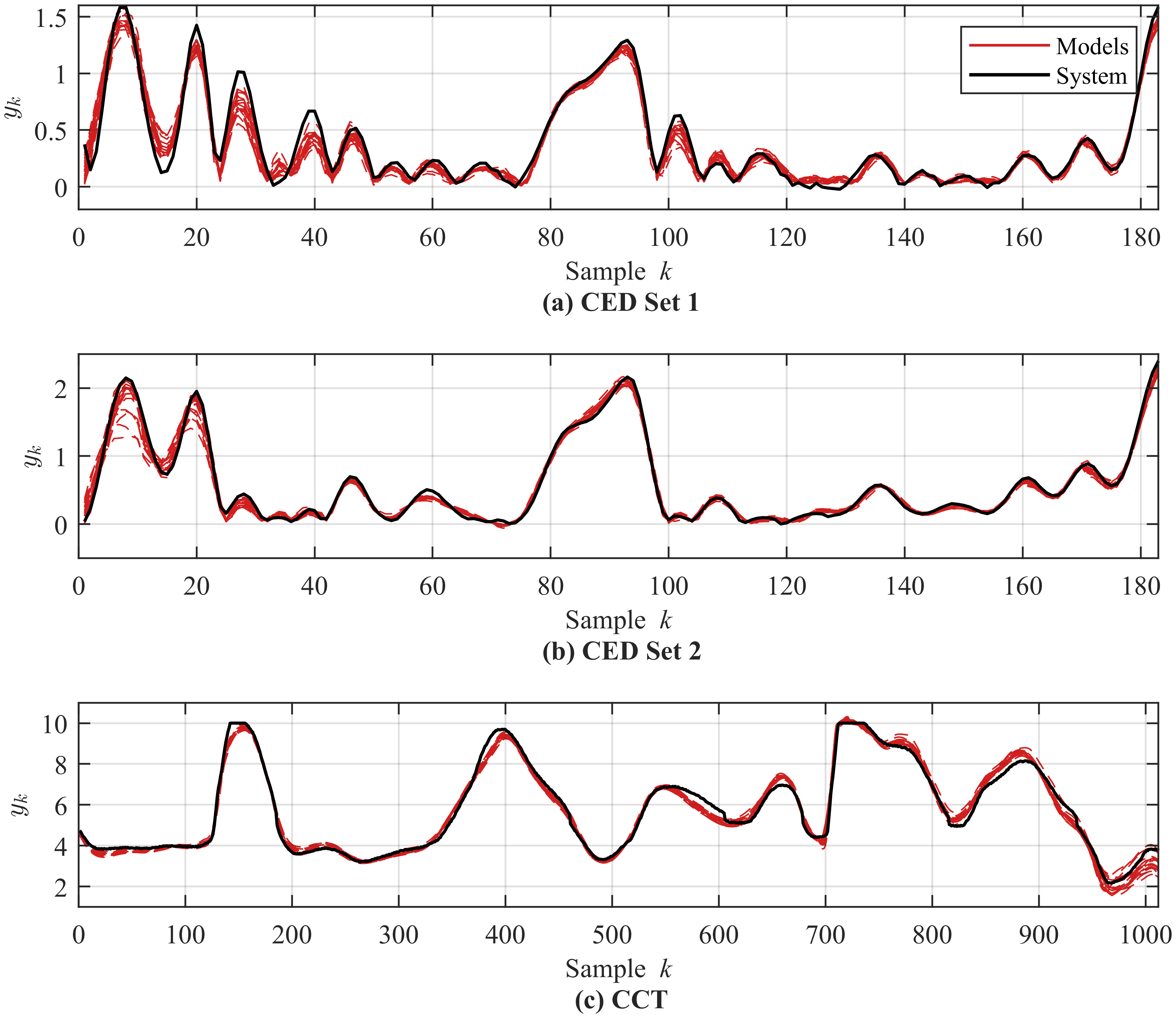}
    \caption{Simulation results of the xFSS-SA models with $n_x = 15$ on the CED and CCT benchmarks. The two CED test sets are presented separately in (a) and (b), while the CCT results are shown in (c).}
    \label{fig:simresults}
\end{figure}

Here, we evaluate xFSS ($n_x \in \{8, 15\}$) against state-of-the-art SysID methods on the Coupled Electric Drives (CED) \cite{wigren2017coupled} and Cascaded Tanks (CCT) \cite{schoukens2017three} datasets.  Table~\ref {tab:benchmark_results_combined} provides a quantitative comparison in terms of RMSE, while Fig.~\ref{fig:simresults} presents representative qualitative simulation results. From these results, we observe that:
\begin{itemize}
    \item On the CED dataset, xFSSs achieve state-of-the-art performance with $n_x=8$. Increasing the state dimension to $n_x=15$ further improves accuracy, with xFSS-SA benefiting the most from the larger state dimension.
    \item On the CCT dataset, xFSS models outperform the existing state-of-the-art methods. In particular, attention-based scheduling enables xFSS-A to achieve the best RMSE, while xFSS-SA matches the performance of CT Subnet despite enforcing stability by design.   
\item xFSS matches the predictive performance of FSS and outperforms NSS while providing an interpretable state-space representation. On the CCT dataset, xFSS effectively scales to $n_x=15$, whereas both FSS and NSS result in failed runs across all trials.
\end{itemize}
Overall, xFSS achieves state-of-the-art prediction accuracy while preserving an interpretable and stable SS representation.

\subsection{Control-Theoretic Interpretation of the xFSS}
\label{sec:interpretability}

This section investigates how the learned FLSs cooperatively construct the identified xFSS-SA. Unlike NSS and FSS, whose dynamics remain opaque, xFSS-SA explicitly parameterizes the scheduling-dependent state-transition matrix $\tilde{\mathbf A}(\tilde{\mathbf z}_k)$, enabling direct interpretation of both the learned scheduling mechanism and the resulting dynamics. The interpretation is organized into four complementary perspectives:

\begin{itemize}
    \item \textbf{Antecedent Space Interpretation:} visualizes how the attention mechanism reshapes the original triangular MFs through the concept of \emph{Context-Aware MF (CAMF)}. 
    
    \item \textbf{Consequent Space Interpretation:} reveals how individual fuzzy rules modify the entries of the scheduling-dependent state-transition matrix.
    
    \item \textbf{Structural Importance Interpretation:} quantifies the relative contribution of each rule to the construction of the overall system dynamics, i.e., $\tilde{\mathbf A}(\tilde{\mathbf z}_k)$.
    
    \item \textbf{Dynamic Regime Interpretation:} explains how the activated fuzzy rules determine the resulting local dynamic behavior through the evolution of the eigenvalues.
\end{itemize}

The analysis is conducted using the trained xFSS-SA obtained for the \emph{CED} benchmark ($n_x=8$ states and $P=5$ fuzzy rules).  For brevity, only the results corresponding to the single variable are presented, while the remaining ones are provided in the \textit{\textbf{Supplementary Material}}.

\subsubsection{Antecedent Space Interpretation}
\label{subsec:camf}

\begin{figure}[t]
    \centering
    \includegraphics[scale=0.45]{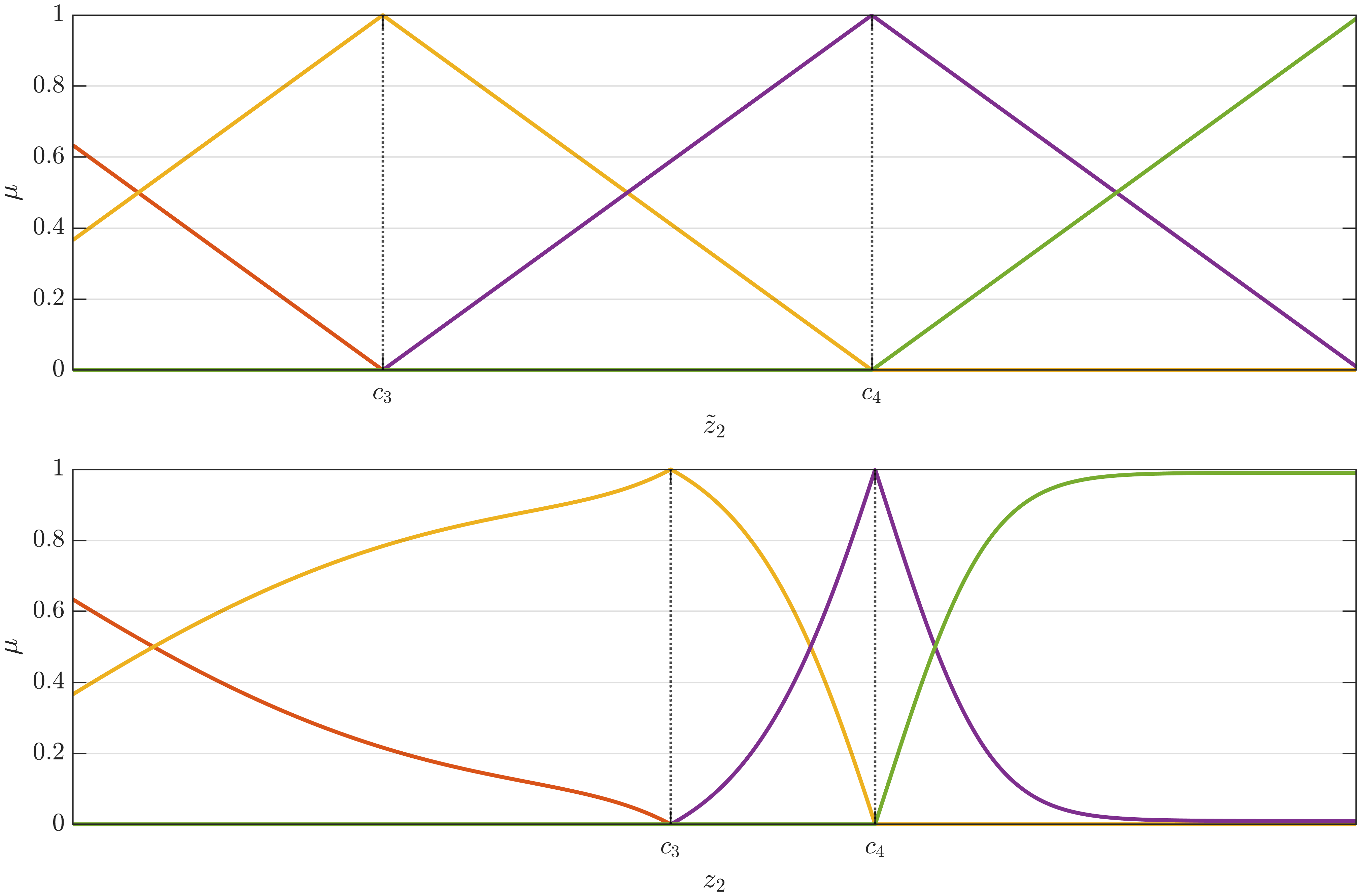}

    \caption{The original MF (top) and the CAMFs (bottom) induced by the attention-based scheduling mechanism. For visualization of the partitions, $z_2$ is swept over $[-5,5]$, while the remaining variables are fixed at $z_{i\neq2}=0$.}
   \label{fig:camf}
\end{figure}

The attention layer induces effective antecedent MFs directly in the original state--input space, $\mathbf z_k=[\mathbf x_k;\mathbf u_k]$, through the composition $\mu_p(F_i(\mathbf z_k))$, where $F_i(\cdot)$ denotes the $i$th component of the attention mapping. We refer to this composite MF as the CAMF. Unlike the original triangular MFs defined over the scheduling variables $\tilde{\mathbf z}_k$, CAMFs describe the effective fuzzy partitions directly in the original operating space $z_k$. From the illustrative partitions in Fig.~\ref{fig:camf}, we observe that:
\begin{itemize}
        \item The attention mechanism transforms the original MFs into smooth nonlinear MFs while preserving the ordering.
        \item The effective support and overlap of neighboring fuzzy rules become operating-point dependent.
        \item Different operating points produce different CAMFs, demonstrating that the antecedent partition is no longer fixed but adapts to the surrounding state--input context.  
\end{itemize}
Consequently, the scheduler allocates different partition resolutions to different operating regions, enabling the dynamics to be constructed from context-dependent fuzzy activations.

\subsubsection{Consequent Space Interpretation}
\label{subsec:structural}

As each scheduling variable $\tilde z_s$ governs the corresponding column of $\tilde{\mathbf A}(\tilde{\mathbf z}_k)$, its influence can be analyzed independently. Each $\tilde z_s$ is therefore swept over its operating range to generate the heatmaps. Fig.~\ref{fig:acolumn} illustrates the resulting heatmap for $\tilde z_4$. Observe: 
\begin{itemize}
    \item The diagonal coefficient, $\tilde a_{4,4}$, remains dominant across the operating range, indicating strong self-excitation of $x_4$. However, its influence reduces moderately between $c_2$ and $c_4$, where the impact on $x_8$ increases.
    \item In contrast to the substantial variations observed in $\tilde a_{4,4}$ and $\tilde a_{8,4}$, the remaining coefficients are nearly invariant across the operating range. This shows that the FLS selectively adapts only the most relevant state interactions.
\end{itemize}
Therefore, each FLS provides a local interpretation of how the corresponding column of $\tilde{\mathbf A}(\tilde{\mathbf z}_k)$ varies. Moreover, coefficient sign changes reveal transitions between reinforcing and suppressing state interactions, indicating that it is not only magnitude-dependent but also direction-dependent.

\subsubsection{Structural Importance Interpretation}
\label{subsec:energy}

\begin{figure}[t]
    \centering
    \subfloat[]{
            \centering
            \includegraphics[scale=0.45]
            {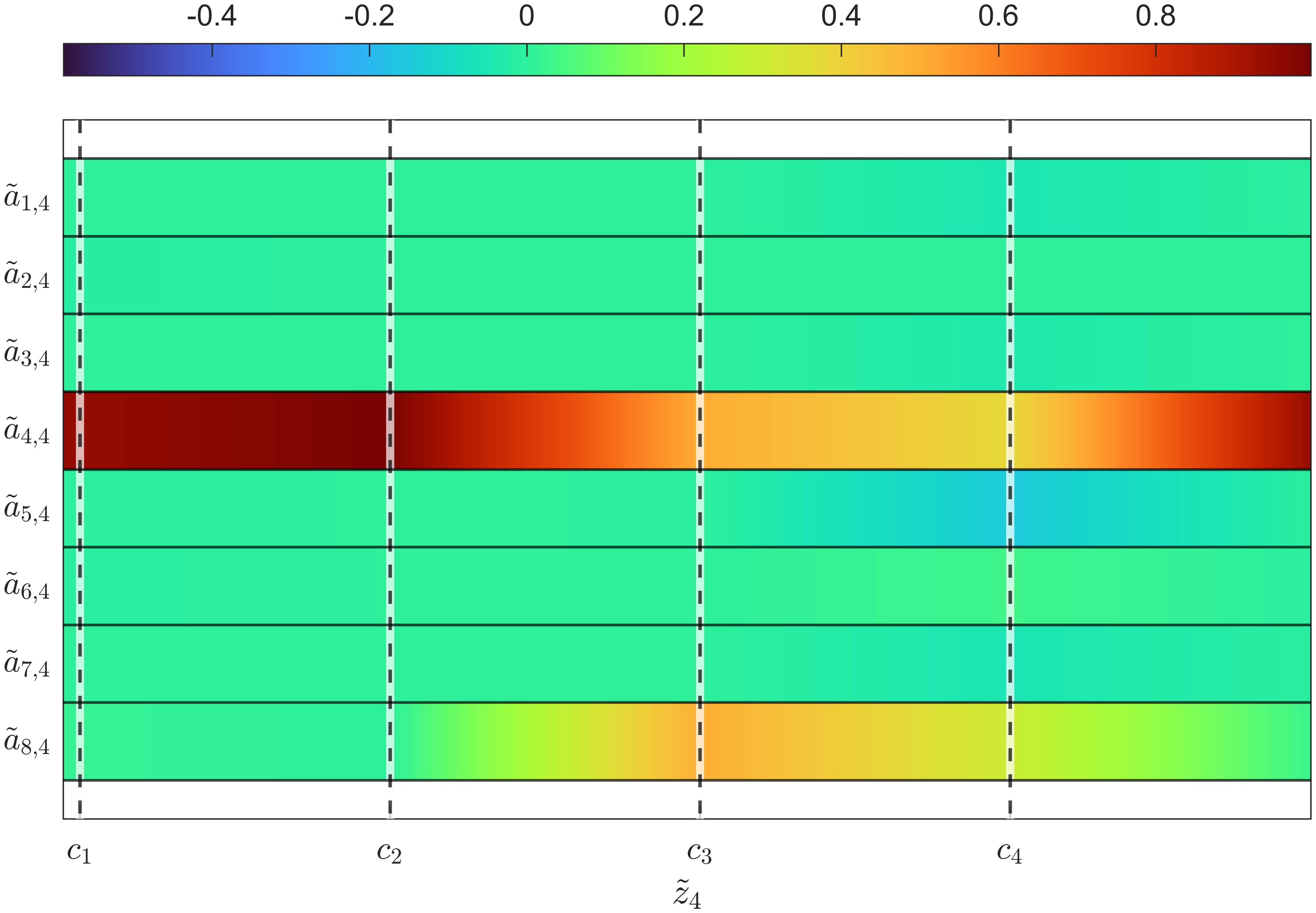}
            \label{fig:acolumn} 
    }
        
    \subfloat[]{
        \includegraphics[scale=0.45]
        {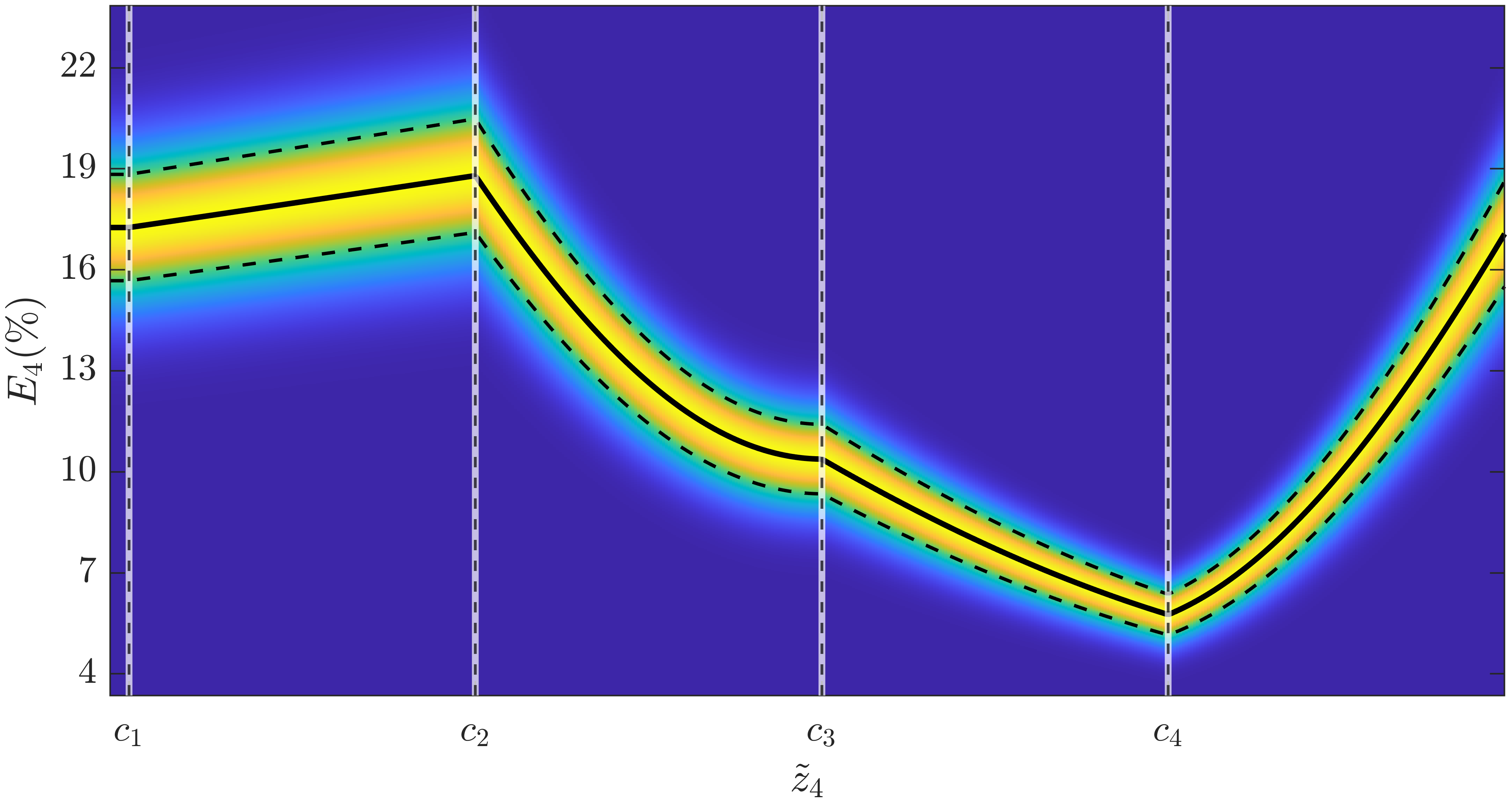}
        \label{fig:energy}
    }

    \subfloat[]{
        \includegraphics[scale=0.52]
        {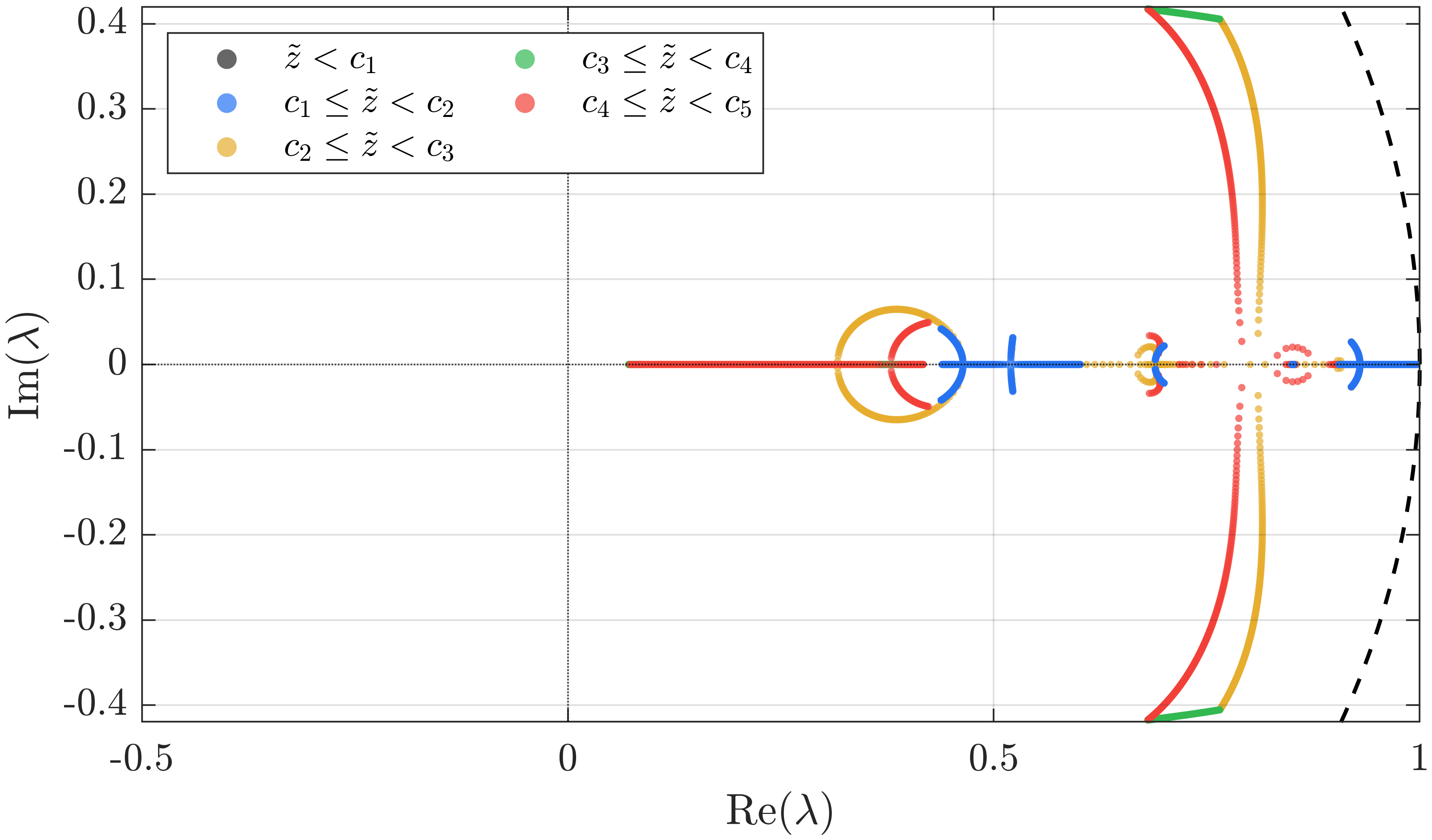}
        \label{fig:eigmigration}
    }
    
    \caption{Rule-level interpretation of the xFSS with respect to the scheduling variable $\tilde{z}_4$: (a) variation of  $\tilde{\mathbf{a}}_4$, color-coded from negative (blue) to positive (red), with dashed vertical lines marking the MF centers; (b) normalized interaction energy, where the bold solid line denotes the mean and the dashed lines denote the mean $\pm$ one standard deviation; and (c) eigenvalue migration across the fuzzy regions.}
    \label{fig:columnchange}
\end{figure}

While the previous subsection explains how individual fuzzy rules modify the local state-transition coefficients, this subsection quantifies their relative structural importance. To this end, the normalized interaction energy of the $s$-th column of $\tilde{\mathbf A}(\tilde{\mathbf z}_k)$ is defined as 
\begin{equation}
    \bar E_s(\tilde z_{s})=
    \frac{E_s(\tilde z_{s})}
    {\sum_{i=1}^{n_x}E_i(\tilde z_{i})}, \quad E_s(\tilde z_{s})=\|\tilde{\mathbf{a}}_s(\tilde z_{s})\|_2^2 
\end{equation}
Since $\bar E_s$ depends on all scheduling variables, $\tilde z_s$ is swept across its operating range while representative values are assigned to the remaining ones. The resulting density plot summarizes the distribution of $\bar E_s(\tilde z_s)$ and therefore reveals how the relative contribution of the corresponding FLS varies across its fuzzy regions, as shown in Fig. \ref{fig:energy}. We observe that:
\begin{itemize}
    \item The interaction energy varies smoothly across the operating range, confirming a continuous redistribution of structural importance between neighboring fuzzy regions.
    \item The normalized energy of $\tilde{\mathbf a}_4$ decreases from $c_2$ toward $c_4$, consistent with the reduction in self-excitation observed in Fig. \ref{fig:acolumn}. Together, this indicates that weaker self-excitation reduces the energy contribution of the corresponding state-transition column.
    \item The narrow standard-deviation bounds around the mean indicate limited sensitivity to the representative values of the remaining scheduling variables.
\end{itemize}
Hence, the interaction-energy analysis complements the coefficient-level interpretation by revealing how neighboring fuzzy regions redistribute the relative contribution of each FLS to the construction of $\tilde{\mathbf A}(\tilde{\mathbf z}_k)$ across the operating range.

\subsubsection{Dynamic Regime Interpretation}
\label{subsec:eigenvalue}

The final step is to investigate how previous analyses translate into dynamics, i.e., the eigenvalues of $\tilde{\mathbf A}(\tilde{\mathbf z}_k)$. To this end, a scheduling variable $\tilde{\mathbf z}_s$ is swept over its range while the remaining ones are fixed and the eigenvalues of $\tilde{\mathbf A}(\tilde{\mathbf z}_k)$ are computed. From the eigenvalue evolution for $\tilde z_{4}$ in Fig.~\ref{fig:eigmigration}, we can observe that:
\begin{itemize}
    \item The eigenvalues evolve continuously across adjacent fuzzy regions, confirming smooth transitions between local dynamic regimes rather than abrupt regime changes. 
    \item For $\tilde z_4 \in [c_1,c_2]$, $\bar E_4(\tilde z_4)$ remains high as an eigenvalue approaches the unit circle, indicating that this interaction channel dominates the slower system dynamics.
    \item The largest eigenvalue changes coincide with regions where $\bar E_4(\tilde z_4)$ varies most significantly. In contrast, the nearly constant interaction energy within $\tilde z_4 \in [c_3,c_4]$ leads to only minor eigenvalue movement, indicating nearly unchanged local dynamics.
\end{itemize}
Thus, we revealed how local rule interactions shape the global dynamics. Different fuzzy regions exhibit distinct dynamic regimes, ranging from overdamped (real eigenvalues) to oscillatory (complex-conjugate eigenvalues) behavior.

\section{Conclusion and Future Work}

This work presented a unified framework for \emph{trustworthy SysID}, centered on the proposed \emph{explainable fuzzy state-space model}. The xFSS model retains the xFODE structure while incorporating stability-by-design state-transition dynamics to ensure stable learned dynamics. A generalized FLS decouples the antecedent and consequent spaces to increase the model's capacity, while attention-based scheduling enables coupled state--input interactions without sacrificing rule-level interpretability. A generalized fuzzy output mapping captures scheduling-dependent output dynamics, and an encoder estimates states from input--output histories, enabling SysID for partially observable systems. Its qLPV SS representation provides a direct control-oriented interpretation of the learned dynamics. An efficient end-to-end learning method further improves training reliability while preserving the fuzzy partitions. Experiments demonstrate that xFSS achieves SysID performance comparable to or better than state-of-the-art non-explainable models, while additionally providing stability guarantees and control-oriented analysis. Overall, these results establish xFSS as a trustworthy model for data-driven SysID.

Future work will extend the framework with uncertainty quantification, addressing another fundamental pillar of trustworthy SysID, and investigate the use of xFSS for controller design toward a trustworthy learning-to-control framework.

\section*{Acknowledgment}
The authors acknowledge using ChatGPT to refine the grammar and enhance the expression of English.

\bibliographystyle{IEEEtran}
\bibliography{bibtex/bib/IEEEabrv,bibtex/bib/cites}
\end{document}